\documentclass[aps,prl,reprint,twocolumn,superscriptaddress,nofootinbib, showkeys]{revtex4-2}
\pdfoutput=1
\usepackage{float}
\usepackage[utf8]{inputenc}
\usepackage[english]{babel}
\usepackage{amsmath, amssymb}
\usepackage{graphicx}
\usepackage{hyperref}
\usepackage{booktabs}
\usepackage{xcolor}
\usepackage{dcolumn}
\newcommand{\ket}[1]{|#1\rangle}
\newcommand{\bra}[1]{\langle#1|}
\usepackage{soul} 

\definecolor{darkgreen}{RGB}{0, 128, 0}

\def\ib{{\rm IB}}
\def\pol{{\rm Pol}}

\def\uib{U_{\rm IB}}

\def\Eq#1{Eq.~(\ref{#1})}

\begin{document}

\title{Topological parity protection and Anderson orthogonality catastrophe \\ in the Fermi Polaron}

\author{Hugo Catal\'a}
\email{hugo.catala@ific.uv.es}
\affiliation{Instituto de F\'{\i}sica Corpuscular, Universitat de Val\`encia -- Consejo Superior de
Investigaciones Cient\'{\i}ficas, Parc Cient\'{\i}fic, E-46980 Paterna, Valencia, Spain.}

\author{Germ\'an Rodrigo}
\affiliation{Instituto de F\'{\i}sica Corpuscular, Universitat de Val\`encia -- Consejo Superior de
Investigaciones Cient\'{\i}ficas, Parc Cient\'{\i}fic, E-46980 Paterna, Valencia, Spain.}
\date{\today}

\begin{abstract}
We demonstrate a parity-protected topological crossover in the Fermi polaron with up to $N=24$ qubits on a quantum processor, where $N-2$ qubits represent the Fermi sea, one the impurity, and an ancilla implements Ramsey interferometry. Above a critical threshold at $N=12$, multi-branch spectral analysis reveals a universal Cooper-pair parity bifurcation as direct evidence of the Anderson orthogonality catastrophe. Analyzing fundamental and higher-order spectral excitations uncovers well-defined asymptotic susceptibility splittings, confirming that polaron renormalization is protected by bath parity.
\end{abstract}


\maketitle
Fermi polarons, constituted by mobile impurities coherently dressed by particle-hole excitations of a surrounding Fermi sea, represent a paradigmatic challenge in quantum many-body physics~\cite{Massignan2014,Chevy2010,Scazza2017,Kohstall2012,Koschorreck2012,Massignan2026}, with recent experimental and theoretical breakthroughs uncovering mediated polaron interactions, strong-drive dynamics, heavy-impurity mass gaps, and hybrid or low-dimensional regimes~\cite{Scazza2022,Muir2022,Baroni2024,BaroniRev2024,Pessoa2024,Parish2025,Vivanco2025,ChenSchmidt2025,ShiCui2026}. Quantum Computing (QC) demonstrations have successfully mapped the polaron-molecule transition on Noisy Intermediate-Scale Quantum (NISQ) devices using few-qubit registers ($N \le 10$ qubits)~\cite{Catala2026,CatalaVQC2026}. However, in the few-body limit, the discrete energy spacing obscures the collective behaviour expected in the thermodynamic limit~\cite{Bloch2012,Georgescu2014,Feynman1982}.

In this letter, we address the transition from discrete to continuous physics by simulating polaron systems of up to $N=24$ qubits on a quantum processor. We observe a critical threshold at $N=12$, where a systematic spectral bifurcation emerges depending on the parity of Cooper pairs in the Fermi bath. This effect provides evidence that the parity splitting is a discrete manifestation of the Anderson orthogonality catastrophe (AOC), which is driven by the Pauli exclusion principle~\cite{Schirotzek2009, Ralph1995}.

We base our analysis on the effective lattice Hamiltonian from Ref.~\cite{Catala2026}, which describes an impurity interacting with a quasi-1D Fermi bath~\cite{McGuire1965,Doggen2013,Guan2013,HuWangLiu2025,Pascual2025}. To access the quantized energy levels and Fermi surface occupation explicitly, we express the effective Hamiltonian in momentum space:
\begin{equation}
H_{\text{eff}} = \sum_{k} \epsilon_{k} c_{k}^\dagger c_{k} + \frac{\uib}{N} \sum_{k,q} c_{k+q}^\dagger c_{k} d^\dagger d,
\label{eq:Heff}
\end{equation}
where $\epsilon_{k}=-2t_{ij}\cos(k)$ is the quasi-1D dispersion relation, with $t_{ij}$ denoting the nearest-neighbour hopping amplitude serving as the fundamental energy unit, $k$ the quantized momentum in the lattice, and $\uib$ the impurity-bath interaction strength. The operators $c_{k}^{\dagger}$ ($c_{k}$) and $d^{\dagger}$ ($d$) create (annihilate) bath fermions with momentum $k$ and the impurity, respectively, while $q$ denotes the discrete momentum transfer during scattering.

To simulate the many-body dynamics governed by $H_{\text{eff}}$, the time-evolution operator $U(t) = e^{-iH_{\text{eff}}t}$ was implemented via a first-order Trotter-Suzuki decomposition in a quantum circuit model. The initial Fermi sea ground state $\ket{\text{FS}}$ was prepared through cascaded, particle-conserving fermionic hopping gates, mapping momentum-space operators to physical qubits via the Jordan-Wigner transformation. To extract the polaron energy $E_{\text{Pol}}$ from the quantum circuit, an ancilla qubit was coupled to the impurity via a many-body Ramsey interferometry sequence~\cite{Catala2026,Cetina2016}, measuring the real-time Loschmidt echo $S(t) = \bra{\text{FS}} e^{iH_0 t} e^{-iH_{\text{eff}}t} \ket{\text{FS}}$. Readout Error Mitigation~(REM) and Zero-Noise Extrapolation~(ZNE) were applied to mitigate quantum errors. A final Fast Fourier Transform~(FFT) of $S(t)$ yields the spectral function $A(\omega) = \text{Re}\int_{0}^{T_{\max}} dt\,e^{i\omega t} S(t)$, whose dominant quasiparticle peaks determine the polaron energy branches $E_{\text{Pol}}$.

To understand the microscopic origin of the parity splitting in $E_{\text{Pol}}$, we first perform an analytical estimation in the weak-coupling limit by treating $\uib$ perturbatively within the variational particle-hole expansion framework~\cite{Mahan2000,Chevy2006,CombescotGiraud2008,ProkofevSvistunov2008}. The second-order contribution to the energy of $\ket{\text{FS}}$ is given by:
\begin{equation}
    E_{\text{Pol}} \approx \Delta E^{(2)} = \sum_{p,h} \frac{|\langle \text{FS} | H_{\text{int}} | \text{FS}_{ph} \rangle|^2}{E_0 - E_{ph}},
\label{eq:perturbation}
\end{equation}
where $H_{\text{int}}$ is the scattering term from~\Eq{eq:Heff}, $E_0$ is the unperturbed ground-state energy, and the sum runs over all particle ($p$) and hole ($h$) excitations with energy $E_{ph}$~\cite{Fetter2003,MoraChevy2009,Punk2009}. In a finite system of size $N$, momenta are quantised as $k_n = 2\pi n / N$, and the summation limits in~\Eq{eq:perturbation} are dictated by the number of Cooper pairs $M = (N-2)/2$, leading to a strict parity dichotomy:
If $M$ is odd, an unpaired fermion occupies the highest level at the Fermi momentum $k_F$, restricting the phase space for impurity scattering via Pauli blocking~\cite{Schirotzek2009} and laying the microscopic basis for the AOC as the system scales. Evaluating the self-energy difference between Cooper-pair odd and even sectors, the dominant contribution arises from the singular blocked channel at the Fermi surface:
\begin{equation}
\Psi_P \equiv \Delta E_{M-\text{odd}}^{(2)} - \Delta E_{M-\text{even}}^{(2)} \approx \frac{|\bra{{\rm FS}} H_{\text{int}} \ket{{\rm FS}_{k_F}}|^2}{\Delta E_{\text{gap}}},
\label{eq:blocked_states}
\end{equation}
where $\ket{{\rm FS}_{k_F}}$ denotes the state with the blocked particle-hole excitation. Since from \Eq{eq:Heff} the interaction scales as $U_{\ib}/N$ and the finite-size energy gap near the Fermi surface scales as $\Delta E_{\text{gap}}= E_0 - E_{{\rm FS}} \approx v_{F}\Delta k = v_{F}(2\pi/N)$, the weak-coupling parity gap simplifies to:
\begin{equation}
\Psi_P(N) \approx (-1)^M \frac{U_{\ib}^2}{N v_F},
\label{eq:analytical_scaling}
\end{equation}
where $v_F = 2t_{ij} \sin(k_F)$ is the Fermi velocity, which dictates the inverse density of states at the Fermi surface; a larger $v_F$ implies a stiffer Fermi sea with a wider spacing $\Delta E_{\text{gap}}$, suppressing perturbative contributions. The quadratic scaling $\Psi_P \propto U_{\ib}^2$ in \Eq{eq:analytical_scaling} holds in the weak-coupling Rayleigh-Schr\"odinger regime ($U_{\ib} \ll \Delta E_{\text{gap}}$), where $\Delta E_{\text{gap}}$ is independent of $U_{\ib}$. In the intermediate-to-strong coupling regime ($U_{\ib}/t_{ij} \ge 1.0$, where $U_{\ib} \gtrsim \Delta E_{\text{gap}}$), a non-perturbative Brillouin-Wigner or variational Chevy resummation~\cite{Chevy2006,CombescotGiraud2008} self-consistently replaces the bare denominator $E_0 - E_{ph}$ with $E_{\text{Pol}} - E_{ph} \propto U_{\ib}$ across proliferating collective modes, cancelling one power of $U_{\ib}$ and driving a crossover to linear ($\propto U_{\ib}$) energy dispersion.

The AOC postulates that the many-body ground state of a Fermi gas becomes orthogonal to its perturbed state in the presence of a localized impurity as $N \rightarrow \infty$, driven by an infrared divergence of infinitesimal particle-hole excitations at the Fermi surface~\cite{Anderson1967,Knap2012,Schmidt2018,HuWangLiu2025,ChenSchmidt2025}. Although an infinite bath cannot be simulated in finite quantum registers, tracking the finite-size scaling of the parity blockade and the subsequent collapse of angular susceptibilities with a sufficient number of qubits may capture the onset of the AOC, demonstrating how Pauli blocking at the Fermi surface maps the discrete-to-continuous crossover on a NISQ device.

Because finite-time Ramsey evolution ($T_{\max} = 5.0\,\hbar/t_{ij}$) restricts frequencies to a discrete grid of resolution $\Delta\omega = 2\pi/T_{\max} \approx 1.25\,t_{ij}$~\cite{Catala2026,Cetina2016,Parish2016,Adlong2020,Vivanco2025}, relying on raw spectral maxima yields artificial quantised jumps (``staircase'' artefacts) as $U_\ib/t_{ij}$ varies, rendering the differential susceptibility $\chi_N = dE_{\pol}/dU_{\ib}$ ill-defined. To overcome this limitation, we employ sub-bin quadratic interpolation by fitting local spectral peaks to a continuous parabola~\cite{Press2007}:
\begin{equation}
E_\pol = \omega_c + \frac{\Delta \omega}{2} \left( \frac{A_l - A_r}{A_l - 2A_c + A_r} \right),
\label{eq:parabolic}
\end{equation}
where $\omega_{c}$ is the central bin frequency with maximum amplitude $A_{c}$, and $A_{l}, A_{r}$ are the amplitudes of the adjacent bins at $\omega_{c} \mp \Delta\omega$. Interpolating the relative spectral weight across these three points~\cite{Weisse2006} suppresses grid discretization artefacts and enables high-fidelity extraction of the differential susceptibility.

The emergence of many-body symmetries is quantified by the growing separation between quasiparticle branches of alternating parity in the number of Cooper pairs, analogous to odd-even effects in confined fermionic systems~\cite{Matveev1997, vonDelft2001}. In our implementation, we denote by $E_N^{(i)}(\uib)$ the polaron energy as a function of the interaction strength $\uib$, where $i=1$ represents the fundamental branch, and $i\ge 2$ are higher-order spectral excitations. We observe that the energy separation $|E_N^{(i)}(\uib) - E_{N+2}^{(i)}(\uib)|$, with $\uib/t_{ij} \ge 1.0$, scales linearly with $\uib$. Consequently, the fundamental observable governing the bifurcation is the dimensionless differential susceptibility $\chi_N^{(i)} = \langle dE_N^{(i)}/d\uib\rangle = \tan\theta_N^{(i)}$, which defines the $\uib$-independent susceptibility splitting between adjacent parity sectors:
\begin{align}
    \Delta\chi^{(i)}_N &= |\chi_N^{(i)} - \chi_{N+2}^{(i)}|~,
\label{eq:delta_def}
\end{align}
or in angular form, $\Delta\theta^{(i)}_N = |\theta_N^{(i)} - \theta_{N+2}^{(i)}|$.
Our results, summarised in Table~\ref{tab:scaling_analysis}, reveal a systematic alternating dichotomy in the susceptibility of the fundamental spectral branch ($\chi_{\text{even}}^{(1)} \approx 0.1583(2)$ vs.\ $\chi_{\text{odd}}^{(1)} \approx 0.0783(2)$) that extends across higher-order spectral branches $i=2,3$, where each parity transition yields $\Delta\chi^{(i)}_N \approx  0.080$ ($\Delta\theta^{(i)}_N \approx 4.5^\circ$)~\cite{Dukelsky2004}. Building upon the $1/N$ dependence in \Eq{eq:analytical_scaling}, the susceptibility splitting across the range $N \in [12, 24]$ follows an affine scaling law~\cite{Schirotzek2009}:
\begin{equation}
     \Delta\chi^{(i)}_N = \frac{\mathcal{A}_\chi^{(i)}}{N} + \Delta\chi_\infty^{(i)}~,
\label{eq:scaling_law}
\end{equation}
yielding via ordinary least squares regression an asymptotic susceptibility gap $\Delta\chi_\infty^{(1)} = 0.0800(5)$ and angular separation $\Delta\theta_\infty^{(1)} = 4.50(3)^\circ$ with slope $\mathcal{A}_\chi^{(1)} = 0.005(8)$ 
While $\mathcal{A}_\chi^{(1)}$ encodes the leading $1/N$ behaviour of \Eq{eq:analytical_scaling}, the Trotterised evolution incorporates non-perturbative multi-particle-hole dressing~\cite{CombescotGiraud2008,SchmidtEnss2011,HuWangLiu2024}. Above $N = 12$, the $1/N$ dilution is compensated by the proliferation of collective scattering channels near $k_F$, stabilising the finite macroscopic intercept $\Delta\chi_\infty^{(1)}$. This confirms that the parity bifurcation is a robust physical feature of the polaron-molecule transition~\cite{Catala2026,Punk2009,Yan2019,Ness2020,Fritsche2021,ShiCui2026}.

\begin{table}[htbp]
\centering
\caption{\textbf{Spectral angles of the Fermi polaron.} Angular susceptibilities $\theta_N^{(i)} = \arctan(\chi_N^{(i)})$, with $\chi_N^{(i)} = \langle dE_{\text{Pol}}^{(i)}/d\uib\rangle$ and $\uib/t_{ij} \ge 1.0$, of the fundamental spectral branch ($i=1$) and higher-order spectral excitations ($i=2,3$). The number of Cooper pairs is $M = (N-2)/2$, where $N$ is the number of qubits representing $N-2$ fermions in the Fermi sea, one impurity, and one ancilla.
}
\label{tab:scaling_analysis}
\footnotesize
\begin{ruledtabular}
\setlength{\tabcolsep}{2.2pt}
\begin{tabular}{@{}ccccc@{}}
$N$ & $M$ & $\theta_N^{(1)}\,(^\circ)$ & $\theta_N^{(2)}\,(^\circ)$ & $\theta_N^{(3)}\,(^\circ)$ \\
\hline
$12$ & $5$  & 4.51 & 13.25 & 22.04  \\
$14$ & $6$  & 8.99 & 17.44 & 27.10  \\
$16$ & $7$  & 4.50 & 13.27 & 21.98  \\
$18$ & $8$  & 8.99 & 17.12 & 26.98  \\
$20$ & $9$  & 4.50 & 13.28 & 21.96  \\
$22$ & $10$ & 9.00 & 17.09 & 26.93 \\
$24$ & $11$ & 4.50 & 13.29 & 21.95  \\
\end{tabular}
\end{ruledtabular}
\end{table}

\begin{table} [htbp]
\centering
\caption{\textbf{Parity gap susceptibility and angular splittings.} Adjacent-pair susceptibility gap $\Delta\chi^{(i)}_N = |\chi_N^{(i)} - \chi_{N+2}^{(i)}|$ and angular separation $\Delta\theta^{(i)}_N = |\theta_N^{(i)} - \theta_{N+2}^{(i)}|$ evaluated across the fundamental ($i=1$) and higher-order ($i=2,3$) excitation branches for system sizes in the range $N \in [12, 24]$.}
\label{tab:multibranch}
\footnotesize
\begin{ruledtabular}
\setlength{\tabcolsep}{0.5pt}
\begin{tabular}{@{}ccccccc@{}}
$N$ & $\Delta\chi^{(1)}_N$ & $\Delta\theta^{(1)}_N\,(^\circ)$ & $\Delta\chi^{(2)}_N$ & $\Delta\theta^{(2)}_N\,(^\circ)$ & $\Delta\chi^{(3)}_N$ & $\Delta\theta^{(3)}_N \,(^\circ)$ \\
\hline
$12$ & 0.0810(13) & 4.48(7) & 0.0787(15) & 4.19(8) & 0.1069(18) & 5.06(9) \\
$14$ & 0.0798(10) & 4.49(6) & 0.0783(14) & 4.17(8) & 0.1081(16) & 5.12(8) \\
$16$ & 0.0808(10) & 4.49(6) & 0.0722(12) & 3.85(7) & 0.1055(15) & 5.00(8) \\
$18$ & 0.0800(10) & 4.49(6) & 0.0720(12) & 3.84(7) & 0.1059(15) & 5.02(8) \\
$20$ & 0.0805(8)  & 4.50(5) & 0.0714(10) & 3.81(6) & 0.1048(12) & 4.97(6) \\
$22$ & 0.0798(8)  & 4.50(5) & 0.0712(10) & 3.80(6) & 0.1050(12) & 4.98(6) \\
\end{tabular}
\end{ruledtabular}
\end{table}


\begin{figure*}[htbp]
    \centering
    \includegraphics[width=1\textwidth]{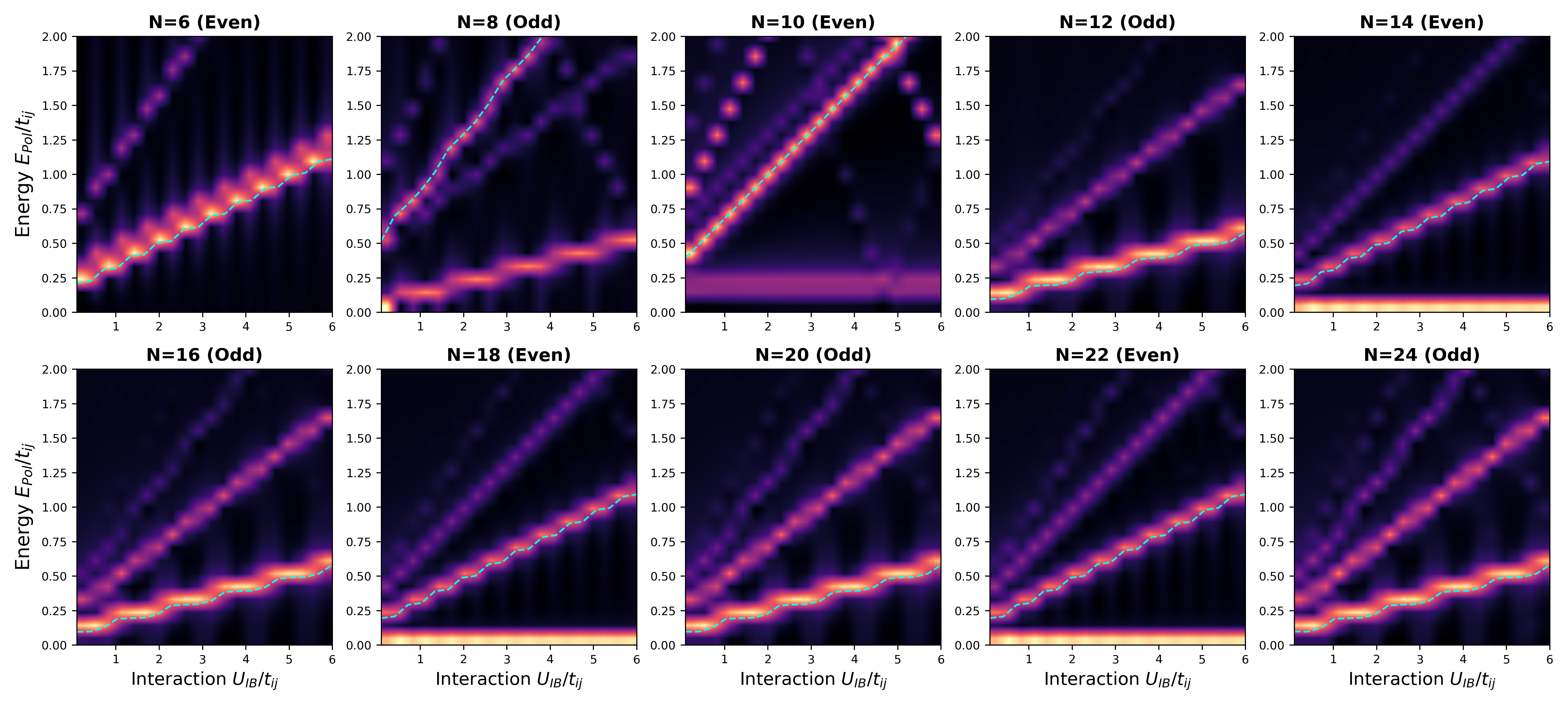}
    \caption{\textbf{Topological crossover to the macroscopic polaron regime and multi-branch angular hierarchy.} Spectral functions $A(\omega)$ for $N = 6$ to $N = 24$ qubits, with cyan dashed curves tracking the interpolated polaron spectral branch $E_{\text{Pol}}/t_{ij}$. In the few-body limit ($N \le 10$), finite-size quantisation induces branch fragmentation and weight inversion into higher harmonics ($\theta_N^{(1)} \approx 21.1^\circ$ in $N = 8$ and $\theta_N^{(1)} \approx 17.6^\circ$ in $N = 10$). Above the critical threshold $N = 12$, the spectrum organises into a parity-quantised hierarchy of multiples of $\chi_0 \approx 0.078$ (Tab.~\ref{tab:scaling_analysis}): (i) closed-shell even systems ($N = 14, 18, 22$) exhibit a non-dispersive baseline at $\omega \approx 0$ ($\theta^{(0)}_N = 0^\circ$), the fundamental polaron branch ($\theta_{\text{even}}^{(1)} \approx 9.0^\circ$, reaching $E_{\text{Pol}}/t_{ij} \approx 1.09$), and even-harmonic excited branches ($\theta_{\text{even}}^{(2)} \approx 17.2^\circ$, $\theta_{\text{even}}^{(3)} \approx 27.0^\circ$); (ii) open-shell odd systems ($N = 12, 16, 20, 24$) display the Pauli-blocked fundamental polaron band ($\theta_{\text{odd}}^{(1)} \approx 4.5^\circ$, reaching $E_{\text{Pol}}/t_{ij} \approx 0.58$) accompanied above by odd-harmonic excited branches ($\theta_{\text{odd}}^{(2)} \approx 13.3^\circ$, $\theta_{\text{odd}}^{(3)} \approx 22.0^\circ$).}
    \label{fig:universal_scaling}
\end{figure*}

To map the transition from the few-body regime ($N \le 10$)~\cite{Catala2026} to the macroscopic limit through the spectral function $A(\omega)$, we utilised the 35-qubit Quantum Red (QRed) cluster at Barcelona Supercomputing Center. During the May 2026 execution window, QRed exhibited median two-qubit gate fidelities exceeding $99.3\%$ and coherence times ($T_1, T_2$, with $T_2 = 122.6\,\mu\text{s}$) surpassing the Trotterised evolution blocks, providing the high-fidelity baseline required to resolve subtle parity-induced spectral features prior to classical post-processing.

As illustrated in Fig.~\ref{fig:universal_scaling}, the spectral evolution across $N \in [6, 24]$ exhibits a sharp topological crossover at $N = 12$. In small registers ($N \le 10$), coarse momentum quantisation ($\Delta k = 2\pi/N$) prevents the formation of a continuous Fermi sea, redistributing spectral weight across discrete harmonics of the fundamental susceptibility unit $\chi_N^{(1)} \approx 0.0783$ ($\theta_N^{(1)} \approx 4.5^\circ$). Specifically, $N = 6$ (even, $M = 2$) displays an incipient even-parity polaron band with $\chi^{(1)}_N \approx 0.159$ ($\theta^{(1)}_N \approx 9.02^\circ$, cyan dashed line from $E_{\text{Pol}}/t_{ij} \approx 0.21$ to $1.11$) and a steeper satellite branch with $\chi^{(2)}_N \approx 0.475$ ($\theta^{(2)}_N \approx 25.39^\circ$), both showing staircase steps. For $N = 8$ (odd, $M = 3$), Pauli blocking from the unpaired fermion at $k_F$ splits the spectrum into three competing trajectories: a suppressed lower band ($\chi^{(1)}_N \approx 0.080$, $\theta^{(1)}_N \approx 4.59^\circ$, spanning $E_{\text{Pol}}/t_{ij} \in [0.10, 0.50]$), a faint intermediate branch ($\chi^{(2)}_N \approx 0.238$, $\theta^{(2)}_N \approx 13.40^\circ$), and an intense upper branch ($\chi^{(3)}_N \approx 0.386$, $\theta^{(3)}_N \approx 21.13^\circ$). At weak coupling ($\uib/t_{ij} < 1$), finite-size confinement inverts the spectral weight in favour of this steep $\theta^{(3)}_N$ branch (tracked up to $E_{\text{Pol}}/t_{ij} = 2.00$), whereas around $\uib/t_{ij} \approx 2.5$ an avoided crossing transfers the global maximum down to the Pauli-blocked $\theta^{(1)}_N$ band which would register as an apparent negative energy jump without branch continuity whilst the upper branch produces an aliasing reflection between $\uib/t_{ij} = 4.0$ and $6.0$. For $N = 10$ (even, $M = 4$), filling saturation suppresses the fundamental $9.0^\circ$ mode into a flat remnant at $E_{\text{Pol}}/t_{ij} \approx 0.16$ ($\chi_N^{(1)} \approx 0.001$, $\theta_N^{(1)} \approx 0.07^\circ$), channelling the dominant weight into the first even harmonic ($\chi_N^{(2))} \approx 0.317$, $\theta_N^{(2)} \approx 17.57^\circ$, reaching $E_{\text{Pol}}/t_{ij} = 2.00$ at $\uib/t_{ij} \approx 5.0$), flanked by a secondary harmonic at $\chi_N^{(3))} \approx 0.633$ ($\theta_N^{(3)} \approx 32.31^\circ$).
Beyond the fundamental polaron mode, the spectral functions in Fig.~\ref{fig:universal_scaling} resolve a complete hierarchy of higher-order multi-particle-hole excitation bands~\cite{CombescotGiraud2008,SchmidtEnss2011,HuWangLiu2024,HuWangLiu2025} whose susceptibilities obey a parity-quantised harmonic selection rule, $\chi_N^{(i)} \approx m\chi_0$, where $m \in \mathbb{N}$ denotes the integer collective harmonic index enumerating successive particle-hole excitation overtones, as quantified in Tab.~\ref{tab:multibranch}. In closed-shell even configurations ($N = 14, 18, 22$), the spectral branches populate the even multiples $m \in \{0, 2, 4, 6\}$, comprising the non-dispersive Fermi-sea baseline near $\omega \approx 0$ ($m = 0$, $\theta^{(0)} = 0.0^\circ$), the fundamental polaron branch ($m = 2$, $\theta_{\text{even}}^{(1)} \approx 9.00^\circ$), and two higher-order collective branches at twice and three times the fundamental slope: $\chi_{\text{even}}^{(2)} \approx 0.310(3)$ ($m = 4$, $\theta_{\text{even}}^{(2)} \approx 17.22^\circ$, reaching $E_{\text{Pol}}/t_{ij} \approx 2.25$ at $\uib/t_{ij} = 6.0$) and $\chi_{\text{even}}^{(3)} \approx 0.510(2)$ ($m = 6$, $\theta_{\text{even}}^{(3)} \approx 27.01^\circ$). Conversely, in open-shell odd configurations ($N = 12, 16, 20, 24$), the static $\omega = 0$ baseline is absent and the spectrum populates the odd multiples $m \in \{1, 3, 5\}$, yielding the Pauli-blocked fundamental band ($m = 1$, $\theta_{\text{odd}}^{(1)} \approx 4.48^\circ$) alongside triple- and quintuple-slope excited harmonics with $\chi_{\text{odd}}^{(2)} \approx 0.2359(4)$ ($m = 3$, $\theta_{\text{odd}}^{(2)} \approx 13.27^\circ$, reaching $E_{\text{Pol}}/t_{ij} \approx 1.67$ at $\uib/t_{ij} = 6.0$) and $\chi_{\text{odd}}^{(3)} \approx 0.4035(8)$ ($m = 5$, $\theta_{\text{odd}}^{(3)} \approx 21.98^\circ$). Extending Eq.~(\ref{eq:delta_def}) across all excitation orders $i=1,2,3$ confirms that the susceptibility splitting between even ($m=2i$) and odd ($m=2i-1$) sectors remains invariant around the fundamental quantum $\chi_0$, as summarized in Table~\ref{tab:multibranch}: $\Delta\chi^{(1)}_N \approx 0.080$ ($\Delta\theta^{(1)}_N \approx 4.50^\circ$), $\Delta\chi^{(2)}_N \approx 0.075$ ($\Delta\theta^{(2)}_N \approx 3.95^\circ$), and $\Delta\chi^{(3)}_N \approx 0.106$ ($\Delta\theta^{(3)}_N \approx 5.03^\circ$). This ordered separation across all sectors confirms that $\Delta\chi^{(i)}$ is an intrinsic, parity-protected topological property of the many-body spectrum~\cite{Catala2026}.

In summary, our quantum demonstrations have mapped the discrete-to-continuous crossover of the Fermi polaron to quantum registers of up to $N=24$ qubits. We established that the parity-dependent susceptibility bifurcation is a coherent feature of the many-body spectrum rooted in the Pauli exclusion principle and the onset of the AOC, rather than a finite-size discretization artifact. Our sub-bin interpolation and multi-branch angular analysis demonstrate that quasiparticle renormalization factors are protected by bath parity across all harmonic orders, reaching a stable macroscopic regime for quantum systems above $N = 12$ qubits. Future work will extend this framework to mediated multi-impurity interactions~\cite{CamachoGuardian2018,Baroni2024} and non-perturbative diagrammatic expansions~\cite{ProkofevSvistunov2008,VanHoucke2020,HuWangLiu2024} using optimized, low-depth quantum algorithms.

The authors thankfully acknowledge the Spanish Supercomputing Network (RES) resources provided by BSC-CNS in MareNostrum5/Quantum-Blue/Quantum-Red to FI-2025-3-0043 activity. Work supported by the Spanish Government and ERDF/EU - Agencia Estatal de Investigaci\'on (MCIU/AEI/10.13039/501100011033), Grant No. PID2023-146220NB-I00, and Generalitat Valenciana - STEP, Grant No. CISPINCOM/2026/004. This work is also supported by the Ministry of Economic Affairs and Digital Transformation of the Spanish Government and NextGenerationEU through the Quantum Spain project.

\bibliographystyle{JHEP}
\bibliography{main}

\end{document}